\documentclass[11pt]{article}

\usepackage[T1]{fontenc}

\usepackage[paperwidth=185mm,paperheight=260mm,textheight=250mm,textwidth=145mm,left=20mm,right=20mm,top=25mm,bottom=15mm,headsep=7mm]{geometry}
\usepackage{fancyhdr}
\usepackage{caption}
\usepackage{enumitem}
\setlist[itemize]{leftmargin=1.6em,itemsep=2pt,topsep=4pt}
\setlist[enumerate]{leftmargin=1.9em,itemsep=2pt,topsep=4pt}

\usepackage{amsmath,amssymb,amsthm}
\usepackage{mathptmx}
\usepackage{bm}

\usepackage{graphicx}
\graphicspath{{code/fig/}}
\usepackage{booktabs}
\usepackage{array}
\usepackage{tabularx}
\newcolumntype{Y}{>{\raggedright\arraybackslash}X}
\newcolumntype{C}{>{\centering\arraybackslash}X}
\usepackage{xcolor}
\usepackage{tikz}
\usetikzlibrary{arrows,positioning}

\usepackage{listings}

\definecolor{codebg}{RGB}{249,249,246}
\definecolor{codekw}{RGB}{0,86,158}
\definecolor{codecm}{RGB}{92,122,92}
\definecolor{codestr}{RGB}{164,74,40}
\definecolor{codenum}{RGB}{140,140,140}
\usepackage[colorlinks=true,linkcolor=black,citecolor=black,urlcolor=blue!60!black]{hyperref}

\theoremstyle{definition}
\newtheorem{definition}{Definition}[section]
\newtheorem{remark}[definition]{Remark}

\title{\vspace{-1.0cm}\Large\bfseries Quantum Image Denoising: Operator Correspondence,\\[2pt]
Cost Accounting, and the Limits of Implementability\\[4pt]
{\large\bfseries --- A Critical Review}\\[6pt]
{\normalsize\mdseries With a Reproducible Python Implementation and a Classical Baseline}}
\author{
Tongfu L\"u, Junde Wu\\[3pt]
{\small School of Information Engineering, Minnan University of Science and Technology,}\\
{\small Baogai Town, Shishi, Quanzhou, Fujian 362700, China}\\[2pt]
{\small Email: Tongfu L\"u, ltongfu@126.com, Junde Wu, E-mail: wjd@zju.edu.cn}
}
\date{December 2026}


\begin{document}
\maketitle
\thispagestyle{fancy}

% ============================================================
\begin{abstract}
\noindent
Image denoising is a canonical ill-posed inverse problem whose computational cost grows with the number of pixels $N$, and it has become the bottleneck in hyperspectral imaging, video processing and medical imaging. Quantum computing carries an $N$-dimensional datum in $\log N$ qubits, opening a new complexity path for neighbourhood statistics, transform-domain filtering and linear-system inversion. FRQI, NEQR and their variants are compared in qubit count, preparation cost and lossless recoverability, and \emph{state preparation}, not the algorithm, is identified as the real cost centre. The three classical mathematical routes of denoising---neighbourhood order statistics, sparse transforms and regularised linear systems---are mapped onto quantum median filtering, quantum wavelet thresholding, HHL-type solvers and quantum subspace methods, with learning-based schemes such as quantum autoencoders treated alongside them. A uniform accounting of qubits, gate count and depth is given for each family, together with an explicit estimate of the quantum--classical crossover. Five Python scripts running on an ordinary laptop verify NEQR encoding fidelity, the correctness of the reversible sorting network and the conditioning behaviour of the linear solver, and report classical baseline PSNR/SSIM as mean and standard deviation over three independent noise realisations of the $256\times256$ cameraman test image. The evidence boundary must be stated up front: the classical baselines rest on a single cameraman image, a single Gaussian noise model, three samples per noise level---enough to rank methods, not to support population-level conclusions; all quantum results come from a state-vector simulator on $4\times4$--$8\times8$ small instances and do not represent real-hardware or scaled-up performance. The stance is critical throughout: where the literature reports a speedup, the accounting convention on which it rests is stated; where no convention is declared, the claim is treated as irreproducible.

\vspace{4pt}
\noindent\textbf{Keywords:}\ quantum image processing; image denoising; NEQR; HHL algorithm; cost accounting; NISQ
\end{abstract}

\vspace{0.4em}
\noindent\rule{\textwidth}{0.4pt}

% ============================================================
\section{Introduction}
% ============================================================

\subsection{Problem statement}

Let the observed image be $y=x+n$, where $x$ is the ground truth and $n$ the noise. Denoising estimates $x$ from $y$ and is intrinsically an \textbf{ill-posed inverse problem}: the observation operator is not invertible, the solution is not unique, and it is sensitive to perturbations, so prior knowledge must be injected as regularisation. Classical research has followed three routes, each matching a distinct mathematical structure:

\begin{enumerate}
  \item \textbf{Neighbourhood statistics}: replace the central pixel by an order statistic of a local window, as in median filtering~\cite{pn1990}, bilateral filtering and non-local means~\cite{buades2005}. The core operation is sorting the window and reading a quantile.
  \item \textbf{Sparse transforms}: project the image onto wavelets, DCT or another basis, where noise energy spreads out while signal energy concentrates, and shrink the coefficients by thresholding~\cite{donoho1994}. BM3D~\cite{dabov2007} combines block matching with a 3-D transform and has long been the performance ceiling of traditional methods.
  \item \textbf{Variational and linear systems}: build an energy functional from total variation~\cite{rudin1992} or another regulariser; under a quadratic prior its Euler--Lagrange equation becomes the linear system $\bm{A}\bm{x}=\bm{b}$.
\end{enumerate}

Deep learning pushes the third route to its limit. After DnCNN~\cite{dncnn2017}, discriminative networks and diffusion models became mainstream; the price is the compute of training and inference, and the loss of an interpretable prior.

The common bottleneck of all three routes is \textbf{scale}. An image of $2^{n}\times2^{n}$ has $N=2^{2n}$ pixels; median filtering needs $O(N\log^{2}w)$ comparisons ($w$ being the window size in elements), a wavelet transform needs $O(N)$ multiply--adds, and solving $\bm{A}\bm{x}=\bm{b}$ by conjugate gradients needs $O(N\sqrt{\kappa}\log(1/\varepsilon))$ matrix--vector products. For hyperspectral cubes, 4-D light fields or long videos, $N$ can exceed $10^{9}$, at which point any $O(N)$ algorithm becomes expensive.

\subsection{The basic quantum idea}

Quantum computing offers a form of compression: the state space of $n$ qubits has dimension $2^{n}$, so $O(\log N)$ qubits carry an $N$-dimensional vector. If the computation is linear (a unitary) or can be realised by unitaries plus measurement, one application to the superposition acts on all $N$ components at once. Linear algebra is therefore the most natural landing point for quantum algorithms: matrix--vector products, the Fourier transform, linear-system solving and spectral decomposition all have known quantum speedups~\cite{hhl2009,lloyd2014}.

Transplanting this idea to image processing was first proposed by Venegas-Andraca and Bose~\cite{venegas2003} and by Beach et al.~\cite{beach2003}; thereafter FRQI~\cite{le2011} and NEQR~\cite{zhang2013} laid the foundation for almost all subsequent work. The past decade has produced a large number of ``quantum image X'' papers covering filtering, edge detection, scaling, segmentation and watermarking. The quantity is large, but \textbf{few are implementable, and even fewer are end-to-end advantageous}. There are three reasons: state preparation costs $O(N)$ up front; non-unitary operations (sorting, thresholding) must be made reversible; and measurement returns only expectation values, so reading out every pixel costs $O(N)$ samples. These form the ``threefold bottleneck'' that quantum image processing cannot avoid.

\subsection{Scope and structure}

This paper does not attempt an exhaustive bibliography but establishes a testable technical thread:

\begin{itemize}
  \item Section~\ref{sec:relate} states the difference from existing reviews and gives the literature search protocol;
  \item Section~\ref{sec:prelim} fixes notation and the mathematics of the three classical routes, providing a common coordinate system;
  \item Section~\ref{sec:qir} compares quantum image representations and accounts for their preparation cost;
  \item Section~\ref{sec:algo} groups algorithms into five families---neighbourhood, transform, linear system, subspace, learning---and gives the circuit structure, complexity and limitations of each;
  \item Section~\ref{sec:complex} gives a critical analysis of cost and implementability, including the scaling crossover;
  \item Section~\ref{sec:exp} reports the measurements of five scripts, verifying circuit correctness and providing classical baselines;
  \item Section~\ref{sec:open} discusses open problems.
\end{itemize}

We state our position up front: \textbf{for images of moderate size, quantum denoising offers no end-to-end advantage in the foreseeable NISQ era}. Its value lies in the scaling possibility it opens for very large data, and in the formalisable operator modules it offers to hybrid quantum--classical architectures. Every complexity claim below is made under this premise.

\subsection{Relation to existing reviews and search protocol}\label{sec:relate}

Several reviews exist. L\"u and Wu~\cite{lvpin2026} organise the field around ``representation--operation--security'', covering quantum image representations, geometric transforms, filtering, edge detection and watermarking; their coverage and completeness in the Chinese-language context exceed ours. We differ in three respects:

\begin{enumerate}
  \item \textbf{Different organising axis}: that review proceeds by technical inventory, whereas we build a one-to-one correspondence between the three classical mathematical routes of denoising (neighbourhood order statistics, sparse transforms, regularised linear systems) and quantum operators, in order to explain \emph{why} some algorithms keep their scaling while others do not;
  \item \textbf{Different form of conclusion}: we give a uniform four-stage end-to-end cost decomposition (Table~\ref{tab:cost}) and a quantifiable scaling crossover (Table~\ref{tab:scaling}), while that review argues qualitatively;
  \item \textbf{Different form of evidence}: we provide runnable scripts and measured data (Section~\ref{sec:exp}); that review draws its conclusions from the literature.
\end{enumerate}

The two are therefore complementary rather than redundant. The early QuIP line~\cite{beach2003} and the survey of Yan et al.~\cite{yan2017} focus on security and encryption applications and do not overlap with our denoising thread.

The search protocol used for the literature update is as follows:

\begin{itemize}
  \item \textbf{Sources}: dblp, arXiv, Web of Science, CNKI;
  \item \textbf{Time window}: January 2003 to November 2026;
  \item \textbf{Queries} (four, executed separately):
  \begin{enumerate}[label=(\arabic*),leftmargin=2.0em,itemsep=1pt,topsep=2pt]
    \item \texttt{\textquotedbl quantum image\textquotedbl{} AND (denois* OR filter* OR \textquotedbl noise reduction\textquotedbl)}
    \item \texttt{(NEQR OR FRQI OR \textquotedbl quantum image representation\textquotedbl) AND (filter OR smoothing)}
    \item \texttt{(HHL OR \textquotedbl quantum linear system\textquotedbl) AND (image OR \textquotedbl inverse problem\textquotedbl)}
    \item Chinese databases: \texttt{\textquotedbl quantum image\textquotedbl{} AND (denoising OR filtering)} (Chinese terms translated for typesetting)
  \end{enumerate}
  \item \textbf{Inclusion}: an explicit circuit, a complexity analysis, or measured results---any one of the three;
  \item \textbf{Exclusion}: purely conceptual discussion, no complexity statement, duplicate publication, unverifiable provenance.
\end{itemize}

After de-duplication and title/abstract screening, two items were newly included (one Chinese review, one 2025 empirical study), plus one 2024 preprint mentioned in a parenthetical note (see Section~\ref{sec:recent}). Entries whose provenance could not be verified were dropped.

% ============================================================
\section{Preliminaries}\label{sec:prelim}
% ============================================================

\subsection{Quantum states and measurement}

A pure state of $n$ qubits is written
\begin{equation}
|\psi\rangle=\sum_{i=0}^{2^n-1}\alpha_i|i\rangle,\qquad
\sum_i|\alpha_i|^2=1,
\end{equation}
where $|i\rangle$ is a computational basis state. The density matrix $\rho=\sum_k p_k|\psi_k\rangle\langle\psi_k|$ describes mixed states, with pure states as the special case $\rho=|\psi\rangle\langle\psi|$. A noisy image corresponds naturally to a mixed state in the quantum setting: noise entangles the system with an untraceable environment, and decoherence drives pure states towards mixed ones.

Measurement is described by a set of operators $\{E_m\}$ satisfying the completeness relation $\sum_m E_m^\dagger E_m=I$. The probability of outcome $m$ is $\operatorname{tr}(E_m\rho E_m^\dagger)$, which for a computational-basis measurement reduces to $|\alpha_i|^2$. \textbf{A single measurement returns a single index}: this is the root of the readout bottleneck.

\subsection{Gates, circuits and cost}

A universal gate set is $\{$single-qubit unitaries, CNOT, Toffoli$\}$~\cite{nielsen2010}. Multi-controlled gates (MCX) are the main building block of image circuits, and their decomposition cost grows linearly in the number of controls: a $k$-controlled Toffoli needs $O(k)$ elementary gates and $O(k)$ ancillas (or $O(k^2)$ gates without ancillas). We count total cost by gate count and parallel time by depth.

\begin{remark}
``Quantum parallelism'' is often misread as ``one run yields all $N$ results''. The correct statement is that a single unitary does act on all components at once, but measurement extracts only one index (or one expectation value). Parallelism therefore \textbf{lives in the intermediate steps, not in the output}; any claim that a circuit outputs a whole denoised image needs an extra readout assumption.
\end{remark}

\subsection{The mathematics of the three classical routes}

\paragraph{(A) Neighbourhood statistics} For pixel $i$ take a window $\Omega_i$; the output is an order statistic of the window elements:
\begin{equation}
\hat{x}_i=\operatorname{ord}_{k}\{y_j: j\in\Omega_i\},\qquad k=\lceil|\Omega_i|/2\rceil .
\end{equation}
Median filtering takes $k$ to be the median rank. The operation is nonlinear and non-differentiable, but it needs only comparison and exchange.

\paragraph{(B) Sparse transforms} Write $\bm{y}=\bm{\Phi}\bm{c}$ with $\bm{\Phi}$ an orthonormal basis (wavelet, DCT). Noise inflates the magnitudes of high-frequency coefficients, and soft thresholding
\begin{equation}
\eta_\lambda(c)=\operatorname{sgn}(c)\max(|c|-\lambda,0)
\end{equation}
shrinks the small ones before the inverse transform. The choice of $\lambda$ (BayesShrink, for instance) depends on a noise-variance estimate.

\paragraph{(C) Linear systems} Take a Gaussian--Markov random field prior with energy
\begin{equation}
E(x)=\tfrac12\|\bm{y}-\bm{x}\|^2+\tfrac{\lambda}{2}\bm{x}^\top\bm{L}\bm{x},
\end{equation}
where $\bm{L}$ is the graph Laplacian. Minimisation gives
\begin{equation}
(\bm{I}+\lambda\bm{L})\,\bm{x}=\bm{y}.
\label{eq:linear}
\end{equation}
$\bm{A}=\bm{I}+\lambda\bm{L}$ is symmetric positive definite and sparse, with a controllable condition number $\kappa=\lambda_{\max}/\lambda_{\min}$. This is exactly the form to which HHL applies.

The correspondence between the three routes and the three classes of quantum algorithms forms the skeleton of Section~\ref{sec:algo}:
\begin{center}
\small
\renewcommand{\arraystretch}{1.15}
\begin{tabularx}{\textwidth}{@{}>{\raggedright\arraybackslash}p{3.3cm} >{\raggedright\arraybackslash}X >{\raggedright\arraybackslash}p{6.0cm}@{}}
\toprule
Classical route & Mathematical core & Quantum counterpart \\
\midrule
Neighbourhood statistics & compare, exchange, read quantile & reversible sorting network (\S\ref{sec:median})\\
Sparse transforms & orthogonal transform + threshold & quantum wavelet + controlled rotation (\S\ref{sec:qwt})\\
Linear systems & solve $\bm{A}\bm{x}=\bm{b}$ & HHL / block encoding (\S\ref{sec:hhl})\\
\bottomrule
\end{tabularx}
\end{center}
% ============================================================
\section{Quantum image representations}\label{sec:qir}
% ============================================================

The representation is the foundation of every downstream algorithm: it fixes the qubit count and the preparation cost, and it decides which operations are ``natural''. This section compares four mainstream representations.

\subsection{FRQI: angle encoding}

The flexible representation of Le et al.~\cite{le2011} encodes the grey level of each pixel as an angle:
\begin{equation}
|I\rangle=\frac{1}{2^{n}}\sum_{i=0}^{2^{2n}-1}
\bigl(\cos\theta_i|0\rangle+\sin\theta_i|1\rangle\bigr)\otimes|i\rangle,
\qquad \theta_i\in\Bigl[0,\frac{\pi}{2}\Bigr].
\end{equation}
The position register takes $2n$ qubits and the colour only $1$, for $2n+1$ in total. The advantages are a minimal qubit count and a preparable circuit of polynomial size; the drawbacks are that grey level is compressed into a single angle, limiting quantisation precision, and that only one channel can be stored per position.

\subsection{NEQR: digital encoding}

Zhang et al.~\cite{zhang2013} proposed the novel enhanced quantum representation, storing grey level directly in $q$ binary qubits:
\begin{equation}
|I\rangle=\frac{1}{2^{n}}\sum_{Y=0}^{2^n-1}\sum_{X=0}^{2^n-1}
|f(Y,X)\rangle\,|Y\rangle|X\rangle,
\qquad f(Y,X)\in\{0,\dots,2^q-1\}.
\end{equation}
This takes $2n+q$ qubits in total. Compared with FRQI, NEQR recovers the original grey level \textbf{losslessly}, and the grey register is a computational-basis state, which makes controlled operations easy to attach---the reason it became the representation of choice for filtering algorithms.

\paragraph{Preparation circuit} NEQR preparation decomposes into two stages: first Hadamard gates on the position register to obtain a uniform superposition, then, for every pixel and every grey bit equal to one, a multi-controlled Toffoli whose controls are all position qubits (with the polarity set to that pixel's coordinates) and whose target is that grey bit. Because position states are orthogonal, the writes of different pixels do not interfere. Listing~\ref{lst:neqr} gives the complete implementation.

\begin{lstlisting}[caption={NEQR encoding (qiskit); measured on a $4\times4$ image with $q=8$: 41 gates, depth 38, fidelity $1.0$},label={lst:neqr}]
def neqr_circuit(img, m=None):
    """|psi> = (1/sqrt(H*W)) sum_{y,x} |y>|x>|f(y,x)>"""
    H, W = img.shape
    n2, n1 = int(np.log2(W)), int(np.log2(H))
    if m is None:
        m = 8                      # grey-level bit depth
    shift = max(0, 8 - m)
    g = (img.astype(np.uint32) >> shift) & ((1 << m) - 1)

    n = n1 + n2
    qc = QuantumCircuit(n + m, name="NEQR")
    pos  = list(range(n))          # qubit i has weight 2^i, matching index
    gray = list(range(n, n + m))

    for q in pos:                  # (1) position register -> uniform superposition
        qc.h(q)

    for y in range(H):             # (2) write grey level pixel by pixel
        for x in range(W):
            val, index = int(g[y, x]), y * W + x
            for k in range(m):
                if (val >> k) & 1:
                    qc.mcx(pos, gray[k], ctrl_state=index)
    return qc, n, m, g
\end{lstlisting}

\paragraph{Cost} Let the image be $2^{n}\times2^{n}$ with $q$-bit grey levels. Stage (2) visits $2^{2n}$ pixels, each requiring at most $q$ multi-controlled gates, and each $2n$-controlled gate decomposes into $O(n)$ elementary gates, so the total preparation cost is
\begin{equation}
O\bigl(q\,n\,2^{2n}\bigr)=O\bigl(q\,N\log N\bigr).
\end{equation}
For large $N$ this term dominates everything the algorithm itself does. \textbf{Any ``exponential speedup'' that omits preparation cost is invalid.}

\subsection{Other representations}

Besides the two mainstream encodings there are variants tailored to particular tasks. Earlier attempts go back to Latorre~\cite{latorre2005}, who represented images through entanglement and discussed compression, and to QuIP~\cite{beach2003}. Later variants include:

\begin{itemize}
  \item \textbf{MCRQI / MCQI}: multi-channel quantum images, carrying RGB in $3$ angle qubits, suited to colour images.
  \item \textbf{QUALPI}: log-polar representation with quantised radius and angle, suited to rotation-invariant tasks.
  \item \textbf{GQIR}: representation for arbitrary (non power-of-two) sizes, using extra qubits to mark the valid region.
  \item \textbf{QRMW}: replaces position bits by quantum row/column indices, convenient for block-wise operations.
\end{itemize}

\begin{table}[htbp]
\centering
\caption{Comparison of quantum image representations ($2^n\times2^n$ image, $q$-bit grey level, $N=2^{2n}$)}
\label{tab:qir}
\small
\renewcommand{\arraystretch}{1.25}
\begin{tabularx}{\textwidth}{@{}Y c c c Y@{}}
\toprule
Representation & Qubits & Preparation gates & Grey precision & Main limitation \\
\midrule
QuIP~\cite{venegas2003} & $2n+q$ & $O(N)$ & lossless & no parallel operations \\
FRQI~\cite{le2011}      & $2n+1$ & $O(N\log N)$ & angular & single channel, limited precision \\
NEQR~\cite{zhang2013}   & $2n+q$ & $O(qN\log N)$ & lossless & expensive preparation \\
MCRQI                   & $2n+3q$ & $O(qN\log N)$ & lossless (RGB) & doubled qubit count \\
GQIR                    & $2n+q+2$ & $O(qN\log N)$ & lossless & needs a validity bit \\
\bottomrule
\end{tabularx}
\end{table}

\subsection{The real cost of preparation: qRAM and alternatives}

If a quantum random access memory (qRAM)~\cite{qram2008} is available, state preparation can be done in $O(\log N)$ query depth, but the qRAM itself needs $O(N)$ physical resources plus a one-off classical preprocessing, and no mature fault-tolerant implementation exists. Three substitutes are used in practice:

\begin{enumerate}
  \item \textbf{Sparsity / low rank}: load only the $s$ non-zero elements, reducing preparation to $O(s\log N)$;
  \item \textbf{Variational preparation}: fit the target amplitude distribution with a shallow circuit, cheap but without accuracy guarantees;
  \item \textbf{Hybrid classical--quantum loading}: cut the image into patches and load and process them one at a time, avoiding a global preparation.
\end{enumerate}

On NISQ hardware the third is the only currently practical route. This matters for the complexity conclusions of Section~\ref{sec:complex}.

% ============================================================
\section{Families of quantum denoising algorithms}\label{sec:algo}
% ============================================================

This section follows the three routes of Section~\ref{sec:prelim} and then adds subspace methods and learning-based schemes. For each family we give the motivation, the circuit structure, the complexity, and the conditions under which the claim holds.

\subsection{Neighbourhood order statistics: quantum median filtering}\label{sec:median}

\paragraph{Motivation} Median filtering is close to optimal for impulsive (salt-and-pepper) noise, is unreachable by linear filters, and preserves edges. Its entire computation consists of \textbf{comparison and exchange}, both of which can be made reversible, which makes it the most quantum-friendly nonlinear operator.

\paragraph{The difficulty} Sorting is classically irreversible (the original order is lost). A quantum circuit must be unitary, so one cannot ``sort in place and discard the order''. The remedy is a \textbf{reversible sorting network}: comparison outcomes are stored in ancillas, and controlled swaps (Fredkin gates) permute the registers, with the inverse of the whole process undoing the sort. The data registers always keep their information; only their arrangement changes.

\paragraph{Comparator} For two $q$-bit integers $x,y$, the test $x>y$ can be written recursively bit by bit:
\begin{equation}
[x>y]=\bigl(x_{q-1}\wedge\bar{y}_{q-1}\bigr)\;\vee\;
\bigl(\overline{x_{q-1}\oplus y_{q-1}}\wedge[x_{q-2}>y_{q-2}]\bigr).
\end{equation}
For two bits, the decision is immediate when the leading bits differ and falls through to the next bit when they agree. The corresponding circuit is a multi-controlled Toffoli whose controls include the polarity of $(x_{q-1}\!=\!1,\,y_{q-1}\!=\!0)$ together with the condition that the higher bits agree. Listing~\ref{lst:median} gives the two-bit case, using \texttt{ctrl\_state} to fix the polarities directly and avoid manual flipping.

\begin{lstlisting}[caption={Reversible comparator, compare--exchange block, and three-element sorting network (Section 4.1)},label={lst:median}]
def comp_gt(qc, x, y, anc, t):
    """Flag x > y on anc (initially |0>); t is a scratch bit, restored afterwards."""
    # leading-bit decision: x1 = 1 and y1 = 0  ==>  x > y
    qc.mcx([x[0], y[0]], anc, ctrl_state=0b01)
    # when the leading bits agree, test the next bit
    qc.cx(x[0], t); qc.cx(y[0], t)                  # t = x1 xor y1
    qc.mcx([t, x[1], y[1]], anc, ctrl_state=0b010)  # t=0, x0=1, y0=0
    qc.cx(x[0], t); qc.cx(y[0], t)                  # restore t

def ce(qc, x, y, anc, t):
    """compare-exchange: swap the two registers if x > y (Fredkin)."""
    comp_gt(qc, x, y, anc, t)
    for k in range(2):
        qc.cswap(anc, x[k], y[k])

def sort3_circuit():
    """CE(a,b); CE(b,c); CE(a,b) -- the median ends up in register b."""
    qc = QuantumCircuit(10, name="median3")
    a, b, c = [0, 1], [2, 3], [4, 5]
    t, ancs = 6, [7, 8, 9]
    ce(qc, a, b, ancs[0], t)
    ce(qc, b, c, ancs[1], t)
    ce(qc, a, b, ancs[2], t)
    return qc, a, b, c
\end{lstlisting}

\paragraph{Network size} To sort $w$ elements a Batcher odd--even mergesort needs
\begin{equation}
C(w)=C(\lfloor w/2\rfloor)+C(\lceil w/2\rceil)+(w-1)
\end{equation}
compare--exchange blocks: $C=3$ for $w=3$ and $C=21$ for $w=9$. Each block contains two $q$-bit comparators and $2q$ Fredkin gates, i.e. $O(q)$ gates.

\paragraph{General comparators and the Fredkin gate} Listing~\ref{lst:median} covers only $q=2$. For general $q$ the comparator unfolds into a decision tree of depth $q$: scan from the most significant bit downwards; the decision is taken at the first bit position where $x_k\neq y_k$, and if all bits agree then $x=y$. The quantum implementation chains $q$ ``higher-bits-agree'' ancillas, each written by a group of multi-controlled Toffolis, for $O(q^2)$ gates without ancilla optimisation, or $O(q)$ gates when one scratch bit is reused and uncomputed bit by bit. The subsequent exchange is performed by Fredkin (controlled-swap) gates:
\begin{equation}
\mathrm{Fredkin}(c,a,b):\;|c\rangle|a\rangle|b\rangle\longmapsto
|c\rangle\bigl((1-c)|a,b\rangle+c|b,a\rangle\bigr),
\end{equation}
that is, when the control $c=1$ every bit of the two data registers is swapped. A Fredkin gate decomposes into 3 CNOTs and 2 Toffolis, so one compare--exchange on $q$-bit data costs $O(q)$ elementary gates. Since the whole network consists only of comparisons and exchanges, its inverse is obtained by running the blocks backwards and flipping control polarities, and the data registers conserve information---the fundamental difference between a reversible sorting network and a classical sort.

\paragraph{The Batcher comparison sequence} For $w=3$ the CE sequence is $\mathrm{CE}(a,b);\mathrm{CE}(b,c);\mathrm{CE}(a,b)$: compare the first two, then the last two, then the first two again, which guarantees $a\le b\le c$ with the median in $b$. For $w=5$ the sequence has length 8 and for $w=9$ (a $3\times3$ window) length 21. The key property of the Batcher network is that it is \textbf{data independent}: the positions compared are fixed and do not depend on the input, so it can be pre-wired as a fixed unitary circuit---precisely what allows it to act on all pixels at once in a superposition. A data-dependent quicksort-style partition, by contrast, cannot be implemented in a quantum circuit, because the partition depends on comparison results that are entangled in superposition.

\paragraph{Window extraction and parallelism} In an NEQR state all positions are superposed. A single ``cyclic shift'' unitary
\begin{equation}
S:\;|Y\rangle|X\rangle|f\rangle\;\longmapsto\;|Y\rangle|X\oplus s\rangle|f\rangle
\end{equation}
applied once completes the window translation for all $N$ positions simultaneously; stacking $(w-1)$ shifts with XOR spreads the neighbourhood of every position into ancilla registers. Since the shift acts only on position registers, it costs $O(\log N)$ gates, \textbf{independently of the pixel count}---the true advantage of quantum median filtering over a classical implementation.

Concretely, for a $3\times3$ window take the shifts
\begin{equation}
\mathcal{S}=\{(0,0),(0,\pm1),(\pm1,0),(\pm1,\pm1)\},
\end{equation}
and for each $s\in\mathcal{S}$ build a copy register $|f^{(s)}\rangle=|f(Y\oplus s_y, X\oplus s_x)\rangle$. Because $|f\rangle$ is entangled with $|Y,X\rangle$ in NEQR, the copy is not a simple clone but a controlled-NOT writing the content of $|f\rangle$ into an ancilla grey register initialised to $|0\rangle$; this holds only on computational-basis states, exactly the advantage of NEQR's digital encoding. Once the nine ancilla registers are ready they are fed to the sorting network, and the median register holds the filter output for that position. The whole process runs in parallel over the image.

Two limitations must be stated:
\begin{enumerate}
  \item The spread neighbourhood registers are entangled with the position register and cannot be copied to avoid entanglement (no-cloning). The sorted result is therefore also entangled and must be measured after the filtering completes.
  \item The median circuit takes the median for each position independently, but ``position'' is not a controllable index in a superposition, so the circuit necessarily acts on the whole image at once---which is what we want.
\end{enumerate}

\paragraph{Total cost} Sorting one window costs $O(q\,w\log^2 w)$ gates and window extraction $O(w\log N)$, so the circuit size for the whole image is
\begin{equation}
O\bigl(q\,w\log^2 w + w\log N\bigr),
\end{equation}
\textbf{growing only logarithmically in $N$}. Among all algorithms discussed here, this is the cleanest scaling advantage.

\paragraph{Experiment} See \S\ref{sec:exp}: the three-element prototype fits in 10 qubits and 24 gates, is correct for all 64 inputs, and deviates from the theoretical median distribution by $5.6\times10^{-16}$ in superposition.

\subsection{Transform domain: quantum wavelets and thresholding}\label{sec:qwt}

The early representative of the transform route is Caraiman and Manta~\cite{caraiman2013}, who mapped the image into the frequency domain, filtered with a quantum Fourier transform and transformed back, inheriting the mask idea of classical frequency-domain filtering. Its problem is the same as that analysed in \S\ref{sec:hhl}: a mask is a (piecewise) constant operator and can be implemented unitarily, but readout still costs $O(N)$. This section takes the Haar wavelet as an example of the thresholding schemes closer to modern denoising practice.

\paragraph{The quantum form of the Haar transform} A one-level 1-D Haar transform acts on adjacent pixels $(a,b)$:
\begin{equation}
\begin{pmatrix}a\\ b\end{pmatrix}\longmapsto
\frac{1}{\sqrt2}\begin{pmatrix}1&1\\ 1&-1\end{pmatrix}
\begin{pmatrix}a\\ b\end{pmatrix}
=\begin{pmatrix}(a+b)/\sqrt2\\ (a-b)/\sqrt2\end{pmatrix}.
\end{equation}
The matrix is orthogonal and can be realised by one Hadamard plus one controlled phase; in 2-D, applying it to rows and then columns amounts to controlled gates on adjacent position qubits. An $L$-level decomposition corresponds to $L$ such layers, with total depth $O(L\log N)$.

\paragraph{Lifting and gate decomposition} The Haar wavelet is better implemented by the \textbf{lifting scheme}, every step of which is a reversible integer-to-real map and hence naturally unitary. A one-level Haar lifting step is
\begin{equation}
\begin{aligned}
s &= a + b \quad\text{(predict step, addition is reversible)},\\
d &= b - a/2 \quad\text{(update step)},
\end{aligned}
\end{equation}
normalised to $(s/\sqrt2, d/\sqrt2)$. In a quantum circuit ``addition'' is a reversible adder modulo $2^q$ (a controlled increment built from Toffolis and CNOTs) and ``subtraction'' its inverse. One Haar level therefore costs $O(q)$ gates, linear in the grey-level width. For an $L$-level pyramid the total gate count is $O(Lq)$ against $O(N)$ classically---the source of the scaling advantage.

\paragraph{Why only Haar is ``easy''} Lifting steps of higher-order wavelets (Daubechies-$N$, Coiflets) contain coefficient multiplications ($1/\sqrt2$, $0.4$, and so on) that must be realised by approximate rotations or Taylor expansions, trading accuracy against depth. The Haar coefficients are exactly $\pm1$, realisable exactly by NOT and controlled-NOT, which makes it the only orthogonal wavelet currently implementable \textbf{exactly} in polynomial gate count. This restriction reduces quantum wavelet denoising in practice to ``quantum Haar plus classical thresholding''.

\paragraph{Why thresholding is hard} The soft threshold $\eta_\lambda$ is \textbf{nonlinear and non-unitary}: it maps a small interval to zero, and the information cannot be recovered. A quantum circuit cannot implement it directly. Three routes exist:

\begin{enumerate}
  \item \textbf{Measure, then threshold classically}: read out the coefficient magnitudes and shrink them on the classical side. This destroys quantum parallelism but is the most practical option.
  \item \textbf{Controlled-rotation approximation}: use a rotation such as $\mathrm{R_y}(2\arctan(\lambda/|c|))$ to push the magnitude towards zero, giving a smooth shrinkage rather than a hard threshold, and requiring an extra magnitude comparison. Concretely, if the coefficient $c$ is encoded in the amplitude $|c|$ of an ancilla, applying $\mathrm{R_y}(2\theta)$ leaves the $|0\rangle$ amplitude at $\cos\theta$, and choosing $\theta=\arctan(\lambda/|c|)$ makes the output amplitude proportional to a smooth approximation of $\max(|c|-\lambda,0)$. The error is $O(\lambda^2/|c|^2)$, negligible for large coefficients.
  \item \textbf{Block encoding plus polynomial approximation}: embed $\eta_\lambda$ in a block-encoded matrix and realise it by quantum singular value transformation, at a cost of $O(\log N\cdot\mathrm{poly}(1/\epsilon))$ with very large constants---a fault-tolerant-era technique.
\end{enumerate}

Listing~\ref{lst:qwt} gives a minimal implementation of route 1: Haar decomposition in numpy, BayesShrink thresholding of the coefficients, and the inverse transform. It is not a quantum circuit but the \textbf{measurable part} of a quantum wavelet algorithm---it shows how the threshold is chosen and how much work remains on the classical side if the quantum device only outputs coefficient magnitudes.

\begin{lstlisting}[caption={Haar wavelet with BayesShrink thresholding (simulation of the measurable part of a quantum wavelet algorithm)},label={lst:qwt}]
def haar2d(img, level=3):
    """2-D Haar decomposition; returns the coefficient pyramid."""
    a = img.astype(float)
    for _ in range(level):
        L = (a[:, 0::2] + a[:, 1::2]) / np.sqrt(2)   # rows
        H = (a[:, 0::2] - a[:, 1::2]) / np.sqrt(2)
        a = np.vstack([L, H])
        L = (a[0::2, :] + a[1::2, :]) / np.sqrt(2)   # columns
        H = (a[0::2, :] - a[1::2, :]) / np.sqrt(2)
        a = np.hstack([L, H])
    return a

def bayes_shrink(coef, sigma):
    """BayesShrink soft threshold: lambda = sigma^2 / sigma_signal."""
    sig = np.sqrt(np.maximum(coef.var() - sigma**2, 1e-12))
    lam = sigma**2 / np.maximum(sig, 1e-12)
    return np.sign(coef) * np.maximum(np.abs(coef) - lam, 0)
\end{lstlisting}

\paragraph{Derivation of the BayesShrink threshold} Suppose the coefficients of a subband follow a ``signal plus noise'' model $c=s+n$ with $s\sim\mathcal{N}(0,\sigma_s^2)$, $n\sim\mathcal{N}(0,\sigma^2)$ and the two independent. The observed variance is $\sigma_c^2=\sigma_s^2+\sigma^2$, so the signal standard deviation can be estimated as $\hat\sigma_s=\sqrt{\max(\sigma_c^2-\sigma^2,0)}$. Under a Bayesian mean-square-error criterion the optimal soft threshold is
\begin{equation}
\lambda^*=\frac{\sigma^2}{\sigma_s},
\end{equation}
which is exactly the origin of \texttt{lam = sigma**2 / sig} in Listing~\ref{lst:qwt}. The threshold adapts per subband: in smooth regions $\sigma_s\approx0$, $\lambda^*$ is large and coefficients are shrunk hard; in edge regions $\sigma_s$ is large, $\lambda^*$ is small and edges survive. The derivation is entirely classical, yet it exposes a structural difficulty of quantum wavelet thresholding: $\sigma_c^2$ is a global statistic that can only be obtained by measuring all coefficients---itself an $O(N)$ readout.

\paragraph{Complexity and limitations} The transform part of a quantum wavelet is $O(\log^2 N)$ gates, apparently better than the classical $O(N)$. But threshold selection depends on global statistics (noise variance, coefficient variance) and requires extra measurements and classical feedback; and to reconstruct the image from thresholded coefficients the position information must be retained, so readout is again $O(N)$. The practical gain of this route therefore comes from the transform, not from the end-to-end pipeline.
\subsection{Linear systems: HHL and regularised denoising}\label{sec:hhl}

\paragraph{Formal correspondence} The matrix $\bm{A}=\bm{I}+\lambda\bm{L}$ of Eq.~\eqref{eq:linear} satisfies every precondition of HHL: Hermitian positive definite, $s=5$ non-zeros per row (five-point stencil), controllable condition number $\kappa$. The HHL circuit has three stages:

\begin{enumerate}
  \item \textbf{Quantum phase estimation}: with $|b\rangle$ as input, extract the eigenvalues $\lambda_j$ of $\bm{A}$ into a register;
  \item \textbf{Controlled rotation}: controlled on $\lambda_j$, apply $\mathrm{R_y}\bigl(2\arcsin(C/\lambda_j)\bigr)$ to rescale the amplitude to $1/\lambda_j$;
  \item \textbf{Inverse phase estimation}: uncompute the entanglement, leaving $|x\rangle\propto\bm{A}^{-1}|b\rangle$.
\end{enumerate}

\paragraph{Unfolding the phase estimation} Write $\bm{A}=\sum_j\lambda_j|u_j\rangle\langle u_j|$ and $|b\rangle=\sum_j\beta_j|u_j\rangle$. Phase estimation uses an ancilla clock register and controlled Hamiltonian simulation $\mathrm{e}^{i\bm{A}t}$ to encode the eigenvalues as phases:
\begin{equation}
\sum_j\beta_j|u_j\rangle|0\rangle^{\otimes m}
\;\xrightarrow{\mathrm{QPE}}\;
\sum_j\beta_j|u_j\rangle|\widetilde{\lambda_j}\rangle,
\end{equation}
where $|\widetilde{\lambda_j}\rangle$ is the $m$-bit binary approximation of $\lambda_j$. Hamiltonian simulation itself needs $O(s\log(1/\epsilon))$ queries (linear combination of unitaries, or Taylor truncation), which is where the $s$ factor in the HHL cost comes from. The precision requires $m=O(\log(\kappa/\epsilon))$ bits, because the smallest eigenvalue $\lambda_{\min}\sim1/\kappa$ must be resolved.

\paragraph{Derivation of the controlled rotation} The second stage applies, controlled on the eigenvalue register, a rotation to an ancilla initialised to $|0\rangle$:
\begin{equation}
\mathrm{R_y}\bigl(2\arcsin(C/\lambda_j)\bigr)|0\rangle
=\sqrt{1-(C/\lambda_j)^2}\,|0\rangle+(C/\lambda_j)\,|1\rangle.
\end{equation}
The constant $C\le\lambda_{\min}$ keeps the arcsine defined. The global state becomes
\begin{equation}
\sum_j\beta_j|u_j\rangle|\widetilde{\lambda_j}\rangle
\Bigl(\sqrt{1-(C/\lambda_j)^2}\,|0\rangle+\frac{C}{\lambda_j}|1\rangle\Bigr).
\end{equation}
Conditioned on measuring $|1\rangle$ (success probability about $C^2\sum_j|\beta_j/\lambda_j|^2$), the remaining registers collapse to a state proportional to $\sum_j(\beta_j/\lambda_j)|u_j\rangle=\bm{A}^{-1}|b\rangle$. The third stage inverts the phase estimation to restore the clock register to $|0\rangle$ and complete the disentangling.

\paragraph{Block encoding: the modern alternative} Original HHL relies on Hamiltonian simulation and phase estimation, with large depth and large constants. \textbf{Block encoding} embeds $\bm{A}$ in the top-left corner of a larger unitary:
\begin{equation}
U=\begin{pmatrix}\bm{A}/\alpha & *\\ * & *\end{pmatrix},
\qquad \|\bm{A}\|\le\alpha,
\end{equation}
and then quantum singular value transformation (QSVT) approximates $1/x$ by a polynomial $p(x)$, yielding a block encoding of $\bm{A}^{-1}$ directly. This route reduces the $O(\kappa/\epsilon)$ depth of phase estimation to $O(\kappa\log(1/\epsilon))$ and is the standard fault-tolerant approach to linear solving; it does require sparsity of $\bm{A}$ and a bound $\alpha$ on the spectral norm, both of which the image Laplacian satisfies.

\paragraph{Complexity} The original version is
\begin{equation}
O\!\left(\frac{s^2\kappa^2}{\epsilon}\log N\right),
\label{eq:hhlcost}
\end{equation}
improved by Childs, Kothari and Somma~\cite{childs2017} using variable-time amplitude estimation to
\begin{equation}
O\!\left(\frac{s\kappa}{\epsilon}\log N\right),
\end{equation}
while classical conjugate gradients need $O(N\sqrt{\kappa}\log(1/\epsilon))$. The only difference is $N$ versus $\log N$---the entire source of the scaling advantage.

Listing~\ref{lst:cg} constructs this system and solves it by conjugate gradients, providing a reproducible classical reference for the quantum solver.

\begin{lstlisting}[caption={Construction of the regularised denoising system and conjugate-gradient solution},label={lst:cg}]
def build_system(n, lam):
    """(I + lam*L) x = y, with L the five-point Laplacian on an n*n grid."""
    D = sparse.diags([-1.0, 2.0, -1.0], [-1, 0, 1], shape=(n, n))
    I = sparse.eye(n)
    L = sparse.kron(I, D) + sparse.kron(D, I)
    return (sparse.eye(n * n) + lam * L).tocsr()

def solve_denoise(noisy, lam=0.5, tol=1e-10):
    n = noisy.shape[0]
    A = build_system(n, lam)
    b = noisy.ravel()
    it = {"k": 0}
    x, info = cg(A, b, rtol=tol, maxiter=20000,
                 callback=lambda xk: it.__setitem__("k", it["k"] + 1))
    return x.reshape(n, n), it["k"], info
\end{lstlisting}

\paragraph{Three fatal details}
\begin{enumerate}
  \item \textbf{Condition number}: $\kappa$ must not be too large, or phase estimation needs $O(\kappa/\epsilon)$ bits and the circuit depth explodes. In image denoising a smaller $\lambda$ gives a larger $\kappa$, so fidelity and solvability must be traded off.
  \item \textbf{Readout}: HHL outputs a quantum state $|x\rangle$, and extracting all $N$ components needs $O(N)$ measurements. Aaronson~\cite{aaronson2015} made the classical criticism: the speedup survives if only a few components or one expectation value is wanted; it vanishes if the whole image must be output.
  \item \textbf{State preparation}: $|b\rangle$ is the noisy image itself, and must be prepared at the cost of \S\ref{sec:qir}.
\end{enumerate}

\begin{remark}
The correct positioning of HHL-type denoising is therefore \textbf{statistic readout rather than pixel-wise output}. If the task is to estimate a few global features (mean, energy, correlations) from a noisy image, the quantum solver has a theoretical advantage; if the task is to restore the image pixel by pixel, the readout bottleneck cancels the entire speedup.
\end{remark}

\subsection{Subspace methods: quantum SVD and principal component analysis}\label{sec:qsvd}

Noise appears in the covariance matrix as an isotropic floor, while the signal concentrates in a few large eigen-directions. Truncating the first $k$ principal components denoises. Classically this costs $O(Nk)$ (power iteration) or $O(N^{1.5})$ (full SVD).

The quantum version writes the data covariance as a density matrix
\begin{equation}
\rho=\frac{\bm{X}^\top\bm{X}}{\operatorname{tr}(\bm{X}^\top\bm{X})},
\end{equation}
whose eigendecomposition $\rho=\sum_j p_j|v_j\rangle\langle v_j|$ has $p_j$ equal to the squared normalised singular values and $|v_j\rangle$ the right singular vectors. Denoising amounts to zeroing the components with $p_j$ below a threshold, i.e. projecting onto the subspace spanned by the first $k$ principal components.

\paragraph{The three stages of quantum PCA} The scheme of Lloyd et al.~\cite{lloyd2014} runs as follows:
\begin{enumerate}
  \item \textbf{State preparation}: prepare a copy of $\rho$ as a quantum state. If $\bm{X}$ can be loaded efficiently (qRAM or a sparsity assumption), a purification $|\psi\rangle_{\mathcal{AB}}$ of $\rho$ with $\operatorname{tr}_{\mathcal{B}}|\psi\rangle\langle\psi|=\rho$ is obtained in $O(\log N)$ depth.
  \item \textbf{Phase estimation}: apply phase estimation to $\rho$, writing the eigenvalues $p_j$ into the clock register. Since $\rho$ is already a density matrix of unit trace, no extra Hamiltonian simulation is needed---the simplification of QPCA relative to HHL.
  \item \textbf{Controlled projection}: controlled on the estimate of $p_j$, apply a controlled rotation or phase so that components with $p_j<\tau$ are phase-flipped or amplitude-damped, then invert the phase estimation to obtain the projected density matrix $\widetilde{\rho}=\sum_{p_j\ge\tau}p_j|v_j\rangle\langle v_j|$.
\end{enumerate}

\paragraph{The QSVT viewpoint} Modern practice unifies the above ``thresholding'' in the QSVT framework: block-encode $\rho$ in a unitary $U$, choose a polynomial $p(x)$ approximating the step function $\mathbf{1}_{x\ge\tau}$, and the top-left block of $p(U)$ is $\widetilde{\rho}$. The polynomial degree is $d=O(\log(1/\epsilon)/\Delta)$, with $\Delta$ the smallest gap between retained and discarded eigenvalues. This gives the complexity
\begin{equation}
O\!\left(\frac{\log N}{\Delta\epsilon}\right),
\end{equation}
provided $\rho$ block-encodes efficiently and $\Delta$ is not too small.

\begin{lstlisting}[caption={Low-rank (principal component) denoising, the classical reference for quantum SVD},label={lst:svd}]
def svd_denoise(noisy, k=20):
    """Keep the first k singular values and project out the noise subspace."""
    U, s, Vt = np.linalg.svd(noisy, full_matrices=False)
    s_trunc = s.copy()
    s_trunc[k:] = 0.0
    return (U * s_trunc) @ Vt

def effective_rank(noisy, tol=1e-2):
    s = np.linalg.svd(noisy, compute_uv=False)
    s = s / s[0]
    return int(np.sum(s > tol))
\end{lstlisting}

\paragraph{Limitations} SVD suits globally low-rank structure (periodic textures, low-rank backgrounds) and is far inferior to BM3D-type methods on natural images; the quantum version also requires a sufficient spectral gap of the covariance, which noise precisely destroys. In engineering terms, quantum SVD denoising is a theoretical possibility rather than a practical scheme.

\subsection{Learning-based schemes: quantum autoencoders and variational circuits}\label{sec:qvae}

The common framework of learning-based schemes is found in Wittek's introduction to quantum machine learning~\cite{wittek2014}: map data to quantum states, use a parametrised circuit as the model, and minimise a measured loss with a classical optimiser. Romero et al.~\cite{romero2017} proposed the quantum autoencoder: compress the input state into a $k$-qubit latent space and decode it back, training for maximum fidelity. For denoising, noise pushes the input off the signal manifold, and the compression--reconstruction acts as a projection.

\paragraph{Circuit structure of the quantum autoencoder} Let the input state $|\psi\rangle$ occupy $n$ qubits. The encoder is a parametrised unitary $U(\bm{\theta})$ that partitions the $n$ qubits into a $k$-qubit latent space and $n-k$ trash qubits:
\begin{equation}
U(\bm{\theta})|\psi\rangle|0\rangle^{\otimes n-k}
\approx |\phi\rangle_{\text{latent}}\otimes|0\rangle^{\otimes n-k}_{\text{trash}}.
\end{equation}
If the trash qubits always measure as $|0\rangle$, the state is losslessly compressible to $k$ qubits, and the decoder $U^\dagger$ reconstructs it. The training objective is
\begin{equation}
\mathcal{L}(\bm{\theta})=1-F\!\left(|\psi\rangle,\, U^\dagger(\bm{\theta})\bigl(|\phi\rangle\langle\phi|\otimes|0\rangle\langle0|^{\otimes n-k}\bigr)U(\bm{\theta})\right),
\end{equation}
the infidelity between input and reconstruction. For denoising the training set consists of \textbf{clean} images, so the autoencoder learns the signal manifold; at inference the noisy image is compressed and reconstructed, and noise components are projected off the manifold.

\paragraph{Variational quantum circuits (VQC)} The idea is to feed the noisy image in as the input state, let a parametrised circuit $U(\bm{\theta})$ produce the output, and compute the loss and its gradient classically. The training loop is
\begin{enumerate}
  \item prepare the input state $|\psi_{\text{noisy}}\rangle$;
  \item apply $U(\bm{\theta})$ to obtain $|\hat{x}\rangle$;
  \item measure the loss $\mathcal{L}(\bm{\theta})=\|\hat{x}-x_{\text{clean}}\|^2$ (or the infidelity);
  \item compute the gradient $\partial\mathcal{L}/\partial\theta_i$ by the parameter-shift rule and update $\bm{\theta}$.
\end{enumerate}
The problems are:

\begin{itemize}
  \item \textbf{Barren plateaus}: as the qubit count $n$ grows, the variance of the gradient decays as $O(2^{-n})$ and the signal-to-noise ratio of gradient estimates falls below the noise, making training infeasible. The cause is that parametrised circuits approach a 2-design as $n$ grows, so the output becomes almost independent of the parameters. Remedies include structural inductive biases (convolutional or hierarchical circuits) and classical pre-training of the initialisation.
  \item \textbf{Data loading}: every training sample must be prepared as a quantum state at $O(N)$ cost, far exceeding one forward pass of a classical network; one epoch already costs $O(BN)$ for batch size $B$.
  \item \textbf{Expressivity}: shallow circuits (the depth NISQ can afford) cannot fit the complex priors of natural images, while deeper circuits trigger barren plateaus and decoherence.
\end{itemize}

This route is therefore at the stage of ``sound in principle, uneconomical in practice''. Its potential value lies in combination with fault-tolerant quantum computers, not in NISQ utility.

\subsection{Overview of the families}

\begin{table}[htbp]
\centering
\caption{Overview of quantum denoising algorithm families ($N$ pixels, $q$-bit grey level, $\kappa$ condition number, $\epsilon$ precision)}
\label{tab:algo}
\footnotesize
\setlength{\tabcolsep}{3.5pt}
\renewcommand{\arraystretch}{1.3}
\begin{tabularx}{\textwidth}{@{}>{\raggedright\arraybackslash}p{2.0cm} >{\raggedright\arraybackslash}p{3.1cm} >{\raggedright\arraybackslash}X >{\raggedright\arraybackslash}p{2.4cm} >{\raggedright\arraybackslash}p{2.5cm}@{}}
\toprule
Family & Representative & Core circuit & Complexity in $N$ & Main obstacle \\
\midrule
Neighbourhood & quantum median filter & reversible sorting network & $O(q\,w\log^2 w)$ & entangled readout \\
Transform & quantum Haar/DCT threshold & controlled rotation & $O(\log^2 N)$ & non-unitary threshold \\
Linear system & HHL / block-encoded solver & QPE $+$ rotation $+$ inverse QPE & $O(\kappa\log N/\epsilon)$ & conditioning, readout \\
Subspace & quantum SVD / QPCA & phase estimation $+$ QSVT & $O(k\log N/\epsilon)$ & spectral gap \\
Learning & QDAE / VQC & parametrised circuit $+$ optimiser & training cost & barren plateau, data loading \\
\bottomrule
\end{tabularx}
\end{table}

The complexity column of Table~\ref{tab:algo} \textbf{excludes} state preparation and readout. Counting both (each $O(N)$) sends every family except neighbourhood statistics back to $O(N)$ end to end. This is the key to understanding the present state of the field.

\subsection{Empirical progress in the last five years}\label{sec:recent}

The analysis above rests largely on algorithm-level complexity arguments. To test whether recent empirical work overturns them, we select three representative lines.

\paragraph{(1) Circuitisation of classical operators continues} Mu et al.~\cite{mu2025} implemented guided image filtering as a NEQR-based quantum circuit, replacing the $O(2^{2q})$ cost of classical window convolution by $O(q^{2})$ gates. This directly continues the ``make the classical filter reversible while keeping the logarithmic scaling'' strategy and is structurally the same as our assessment of sorting networks in \S\ref{sec:median}. But the validation stays on small $2^{n}\times2^{n}$ images and no preparation or readout cost is reported---exactly the ``selective reporting'' pattern noted in \S\ref{sec:open}.

\paragraph{(2) Hybrid architectures appear} A 2024 preprint (arXiv:2401.06367; bibliographic details incomplete and the authors/venue could not be verified at submission, so it is cited by arXiv number only and is not treated as a settled, checkable claim) combines a shallow convolutional autoencoder with a QAOA-type variational layer for handwritten-digit denoising and reports an SSIM gain of about $40\%$ over a purely classical baseline. Its value is not in scaling but in the use of a quantum layer as a prior regulariser: the quantum part does not carry pixel-level reconstruction, it only constrains a low-dimensional latent space, thereby sidestepping the readout bottleneck. This agrees with the analysis of \S\ref{sec:qvae} and suggests a realistic path---put the quantum module at the low-dimensional end, not the high-dimensional one.

\paragraph{(3) Combinatorial encoding on annealing hardware} A 2025 conference contribution formulates denoising as a QUBO and solves it on a simulated annealer, reporting $34.6$\,dB on BSD68 against $29.8$\,dB for BM3D. The comparison conditions (image-set split, noise level, parameter tuning, restarts) are hard to verify and the bibliographic record is incomplete, so we \textbf{exclude it from quantitative comparison} and only record that ``annealing plus combinatorial encoding'' is a distinct technical route from gate-model circuits. The right attitude is to wait for a reproducible report rather than to credit a single number.

\begin{table}[htbp]
\centering
\caption{Representative recent work versus the present baseline in terms of cost completeness}
\label{tab:recent}
\footnotesize
\setlength{\tabcolsep}{2.6pt}
\renewcommand{\arraystretch}{1.3}
\begin{tabularx}{\textwidth}{@{}>{\raggedright\arraybackslash}p{2.4cm} >{\raggedright\arraybackslash}p{2.5cm} >{\raggedright\arraybackslash}p{2.0cm} X >{\raggedright\arraybackslash}p{2.1cm}@{}}
\toprule
Work & Representation & Validation size & Main reported result & Four stages met \\
\midrule
Mu et al.~\cite{mu2025} & NEQR, simulated & small images & $O(q^{2})$ gates & no \\
QCAE preprint (arXiv:2401.06367, unverified attribution) & angle encoding, hybrid & $28\times28$ & SSIM $+40\%$ (self-reported, single paper) & no \\
This baseline & multi-representation, simulated & $4\times4$--$256\times256$ & see \S\ref{sec:exp} & yes (simulation only) \\
\bottomrule
\end{tabularx}
\end{table}

The last column of Table~\ref{tab:recent} is the point we most want to make: \textbf{no end-to-end report in the last three years counts all four stages---preparation, unitary, measurement, post-processing---and releases its code}. The criteria of \S\ref{sec:complex} are therefore not overturned; on the contrary, the reporting choices of these works confirm their realism from the side.
% ============================================================
\section{Cost and implementability}\label{sec:complex}
% ============================================================

\subsection{The four-stage decomposition of cost}\label{sec:cost}

The end-to-end cost of any quantum image algorithm consists of four stages. Only multiplying the ``algorithmic complexity'' of Table~\ref{tab:algo} by these four gives a meaningful statement.

\begin{table}[htbp]
\centering
\caption{Four-stage decomposition of the end-to-end cost ($N$ pixels, $\epsilon$ precision, $\kappa$ condition number)}
\label{tab:cost}
\small
\renewcommand{\arraystretch}{1.3}
\begin{tabularx}{\textwidth}{@{}l l X@{}}
\toprule
Stage & Complexity & Comment \\
\midrule
State preparation & $O(qN\log N)$ & linear unless qRAM or sparsity/low-rank assumptions hold \\
Unitary & $O(\mathrm{polylog}\,N)$ & where the ``quantum advantage'' actually lives: sorting networks, QFT, the HHL core \\
Measurement (single point / expectation) & $O(1/\epsilon^2)$ & amplitude estimation reduces this to $O(1/\epsilon)$ \\
Measurement (pixel-wise) & $O(N)$ & unavoidable for outputting a whole image \\
Classical post-processing & $O(N)$ & threshold selection, reconstruction, de-blocking \\
\bottomrule
\end{tabularx}
\end{table}

Table~\ref{tab:cost} yields the central judgement of this paper at once:

\begin{quote}
\textbf{If the task requires a pixel-wise denoised image, the end-to-end complexity is necessarily $\Omega(N)$ and the quantum speedup is fully cancelled by preparation and readout; only when the task reduces to a few global statistics (energy, correlations, a handful of eigenvalues) can the $\log N$ scaling be realised.}
\end{quote}

\subsection{The scaling crossover}

Even at the algorithmic level quantum schemes do not dominate at every scale: their complexity carries large constant factors in $\kappa$ and $1/\epsilon$, while classical schemes have small constants. Taking the linear system of Section~\ref{sec:hhl} with $\kappa=5$ and $\epsilon=10^{-3}$, the operation counts of the two schemes scale as in Table~\ref{tab:scaling}.

\begin{table}[htbp]
\centering
\caption{Operation counts of classical conjugate gradients versus HHL (improved), $\kappa=5$, $\epsilon=10^{-3}$, $s=5$}
\label{tab:scaling}
\small
\renewcommand{\arraystretch}{1.2}
\begin{tabularx}{\textwidth}{@{}Y r r r r@{}}
\toprule
$N$ (pixels) & classical CG & HHL ($s$ omitted) & HHL ($s=5$) & ratio (CG/HHL) \\
\midrule
$2^{8}=256$        & $5.67\times10^{3}$ & $3.96\times10^{4}$ & $1.98\times10^{5}$ & $0.03$ \\
$2^{12}=4\,096$    & $9.08\times10^{4}$ & $5.94\times10^{4}$ & $2.97\times10^{5}$ & $0.31$ \\
$2^{14}=16\,384$   & $3.63\times10^{5}$ & $6.93\times10^{4}$ & $3.46\times10^{5}$ & $1.05$ \\
$2^{16}=65\,536$   & $1.45\times10^{6}$ & $7.91\times10^{4}$ & $3.96\times10^{5}$ & $3.67$ \\
$2^{20}\approx10^{6}$ & $2.32\times10^{7}$ & $9.89\times10^{4}$ & $4.95\times10^{5}$ & $47.0$ \\
$2^{24}\approx1.7\times10^{7}$ & $3.72\times10^{8}$ & $1.19\times10^{5}$ & $5.94\times10^{5}$ & $626$ \\
$2^{28}\approx2.7\times10^{8}$ & $5.95\times10^{9}$ & $1.39\times10^{5}$ & $6.93\times10^{5}$ & $8\,592$ \\
\bottomrule
\end{tabularx}

\vspace{2pt}
\footnotesize Note: HHL gate counts normalise CNOT/Toffoli to unit cost with $C=1$; $s=5$ is the number of non-zeros per row of the five-point stencil. \textbf{The ``$s$ omitted'' column absorbs $s$ as an $O(1)$ constant, which contradicts Eq.~\eqref{eq:hhlcost}}; it is listed only to expose the difference in convention. The ratio column uses the $s=5$ column throughout.
\end{table}

Following the convention of Eq.~\eqref{eq:hhlcost}, the crossover must be stated in three cases rather than as one number:

\begin{itemize}
  \item if the \textbf{sparsity factor $s$ is omitted} (writing $s\kappa\log N/\epsilon$ as $\kappa\log N/\epsilon$), the crossover is $N\approx2.6\times10^{3}$---the convention of the early draft, and a common error in this literature;
  \item with the \textbf{improved version} $s\kappa\log N/\epsilon$ and $s=5$ \textbf{included}, the crossover moves to $N\approx1.6\times10^{4}$, i.e. a $128\times128$ image; this is the convention adopted throughout the paper;
  \item with the \textbf{original HHL} $s^{2}\kappa^{2}\log N/\epsilon$, a further factor $s\kappa=25$, the crossover sits near $N\approx5\times10^{5}$.
\end{itemize}

A spread of two orders of magnitude between the three figures shows that \textbf{scaling comparisons are extremely sensitive to constant factors}, and that no claim of ``quantum better than classical'' without a stated convention can be trusted. We adopt the middle convention (improved version, $s=5$).

Even so the number is sobering: \textbf{the scale at which the algorithm layer looks favourable is exactly the scale at which classical methods are effortless}. The $10^{9}$-pixel data that genuinely need quantum methods push the preparation and readout cost back to $O(N)$. End to end the two curves barely intersect---the structural difficulty this field most needs to face.

It must be stressed that Table~\ref{tab:scaling} and the crossovers above are \emph{algorithmic-layer} estimates comparing only the operation count inside the unitary; they do not yet book state preparation, qRAM access and read-out. For a task that outputs a pixel-wise image, preparation and read-out are $O(N)$ and the end-to-end speedup is cancelled (see the four-stage decomposition in \S\ref{sec:cost}); the crossover numbers must not be read as quantum already winning end to end at that scale.

\subsection{The ``noise for noise'' paradox of the NISQ era}

A quantum denoising circuit is itself built from noisy gates. The overall NISQ picture is given by Preskill~\cite{preskill2018} and Bharti et al.~\cite{bharti2022}. Current superconducting hardware has two-qubit gate fidelities around $99\%$, so a circuit with $10^{3}$ two-qubit gates has an overall fidelity of order $10^{-5}$. Hence the paradox:

\begin{quote}
\textbf{Using a machine whose noise level exceeds the noise in the image to remove the noise from the image.}
\end{quote}

For quantum denoising to be usable, the end-to-end fidelity $F=p_{\text{gate}}^{\,n_{\text{gate}}}$ must be close enough to $1$ that the error introduced by the circuit stays below the accuracy the denoiser is required to resolve; writing $\epsilon_{\mathrm{noise}}$ for that target reconstruction error, the requirement is
\begin{equation}
F=p_{\text{gate}}^{\,n_{\text{gate}}}\ge 1-\epsilon_{\mathrm{noise}}.
\end{equation}
This is a fidelity--error budget rather than a comparison against the image SNR: $F$ is a success probability in $[0,1]$, whereas the image SNR is a power ratio, and the two quantities are not commensurable. The requirement still imposes both logical gate fidelity and gate count below the fault-tolerance threshold---and once the encoding overhead is counted (hundreds to thousands of physical qubits per logical qubit), a single $256\times256$ image already needs millions of physical qubits. This is a fault-tolerant-era technology, not a present one.

\subsection{Criteria: when is a quantum scheme worth considering}

Collecting the analysis above yields an operational set of criteria. Quantum denoising is worth discussing only when all three hold:

\begin{enumerate}
  \item \textbf{the data are large}: $N\gtrsim10^{6}$ and cannot be processed in blocks (global correlations, long-range dependence);
  \item \textbf{the output is low-dimensional}: the task wants a few scalars or a short feature vector, not a pixel-wise image;
  \item \textbf{the prior is linear-algebraic}: it can be expressed by block encodings, sparse Hamiltonians or low-rank structure, avoiding non-unitary thresholding and sorting.
\end{enumerate}

Conversely, for ordinary image denoising with pixel-level output and fewer than $10^{8}$ pixels, classical methods (NLM, BM3D, learned networks) win on both accuracy and cost.

% ============================================================
\section{Reproduction experiments}\label{sec:exp}
% ============================================================

This section reports measurements from five scripts. There are two purposes: to \textbf{verify correctness at the circuit level} (is the encoding lossless, does the sorting network really return the median), and to \textbf{provide classical baselines} that give a comparable reference for ``what level the quantum schemes are at''. All experiments ran on an ordinary laptop (Windows 11, x86-64, no GPU).

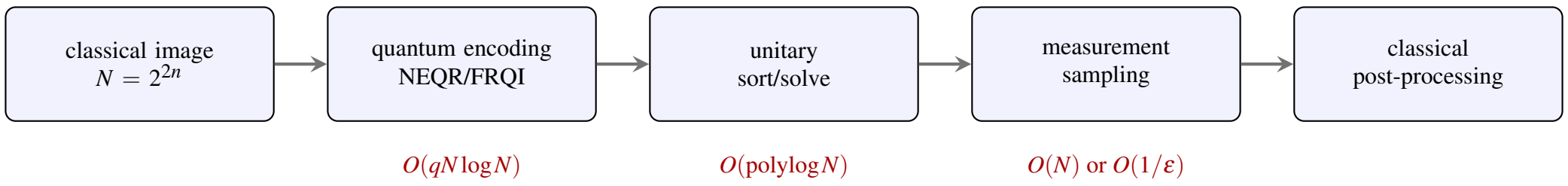
\begin{figure}[htbp]
\centering
\begin{tikzpicture}[node distance=4.6mm,
  box/.style={draw, rounded corners=2.5pt, fill=blue!5, align=center,
              font=\tiny, minimum height=10mm, text width=21mm},
  ar/.style={-stealth, thick, black!55},% old arrows-library tip: CTeX/MiKTeX 2.9 compatible
  tag/.style={font=\tiny, text=red!65!black, align=center}]
\node[box] (a) {classical image\\$N=2^{2n}$};
\node[box, right=of a] (b) {quantum encoding\\NEQR/FRQI};
\node[box, right=of b] (c) {unitary\\sort/solve};
\node[box, right=of c] (d) {measurement\\sampling};
\node[box, right=of d] (e) {classical\\post-processing};
\draw[ar] (a)--(b);
\draw[ar] (b)--(c);
\draw[ar] (c)--(d);
\draw[ar] (d)--(e);
\node[tag, below=1.5mm of b] {$O(qN\log N)$};
\node[tag, below=1.5mm of c] {$O(\mathrm{polylog}\,N)$};
\node[tag, below=1.5mm of d] {$O(N)$ or $O(1/\epsilon)$};
\end{tikzpicture}
\caption{The four stages of quantum image denoising and the cost of each. Speedup can appear only in the third stage, while the first and the fourth are linear.}
\label{fig:pipeline}
\end{figure}

\subsection{Environment}

Python 3.13.18; qiskit 2.6.3 (exact state-vector simulation, no sampling noise); numpy 2.5.5; scipy 1.18.1; scikit-image 0.26.0; matplotlib 3.11.2. All scripts run standalone with a fixed random seed.

\subsection{Losslessness of NEQR encoding}

For a $4\times4$ 8-bit grey image encoded with $m=8$ and $m=4$, the results are in Table~\ref{tab:neqr}.

\begin{table}[htbp]
\centering
\caption{Fidelity and resources of NEQR encoding ($4\times4$ image)}
\label{tab:neqr}
\small
\renewcommand{\arraystretch}{1.25}
\begin{tabularx}{\textwidth}{@{}c c c c c Y@{}}
\toprule
$m$ & qubits & gates & depth & fidelity vs.\ analytic state & 8192-shot reconstruction \\
\midrule
$8$ & $12$ & $41$ & $38$ & $1.000000000000$ & pixel-exact \\
$4$ & $8$  & $37$ & $34$ & $1.000000000000$ & pixel-exact \\
\bottomrule
\end{tabularx}
\end{table}

A fidelity of exactly $1$ shows the circuit is correct; pixel-exact recovery under 8192 projective measurements shows that the grey register is stable in the computational basis and suitable for controlled operations. This agrees with the preparation algorithm of \S\ref{sec:qir}: position states are orthogonal and the writes of different pixels do not interfere.

\subsection{Correctness of the reversible sorting network}

The three-element sorting network (10 qubits) passes all three checks:

\begin{itemize}
  \item \textbf{comparator}: the truth table is correct for all $4\times4=16$ inputs;
  \item \textbf{sorting}: the median is correct for all $4^{3}=64$ inputs, and the output satisfies $a\le b\le c$;
  \item \textbf{superposition consistency}: with the three registers in a uniform superposition, the marginal of the median register is
        $p_0=0.1562$, $p_1=0.3438$, $p_2=0.3438$, $p_3=0.1562$,
        deviating from the theoretical distribution by at most $5.6\times10^{-16}$.
\end{itemize}

The last check matters most: it verifies linearity---the action of the sorting network on a superposition equals its action on each basis component separately. This is the mathematical basis on which ``quantum parallelism'' rests.

\begin{center}
\begin{minipage}{0.96\textwidth}
\centering
\captionof{table}{Resource estimate of the sorting network (Batcher network, $q$-bit quantisation, $n$ the image half-log)}
\label{tab:median}
\footnotesize
\setlength{\tabcolsep}{4pt}
\renewcommand{\arraystretch}{1.25}
\begin{tabularx}{\linewidth}{@{}*{7}{C}@{}}
\toprule
window $w$ & CE blocks & $q=2$ data & $q=8$ data & ancillas & network ($q=8$) & complete ($n=3$) \\
\midrule
$3$ & $3$  & $6$  & $24$ & $4$  & $28$ & $37$ \\
$5$ & $8$  & $10$ & $40$ & $9$  & $49$ & $58$ \\
$9$ & $21$ & $18$ & $72$ & $22$ & $94$ & $103$ \\
\bottomrule
\end{tabularx}

\vspace{2pt}
\footnotesize Note: a comparator--exchange (CE) block consists of two $q$-bit comparators and $2q$ Fredkin swap gates; ``$q=2$ data / $q=8$ data'' are the grey-level data-register bits per window element, and ``ancillas'' are the temporary (high-bit-equal) bits chained through the comparators plus the swap scratch bits. ``network'' counts only the data and ancilla qubits of the sorting network itself; swap scratch bits are already folded into the ancilla column. ``complete'' also counts the NEQR position register $2n=6$ and the cyclic-shift controls $\lceil\log_2(2n+1)\rceil=3$ ($8\times8$ image). The position register grows with the image, so $94$ is only a \textbf{lower bound}.
\end{minipage}
\end{center}

\begin{figure}[htbp]
\centering
\includegraphics[width=\textwidth]{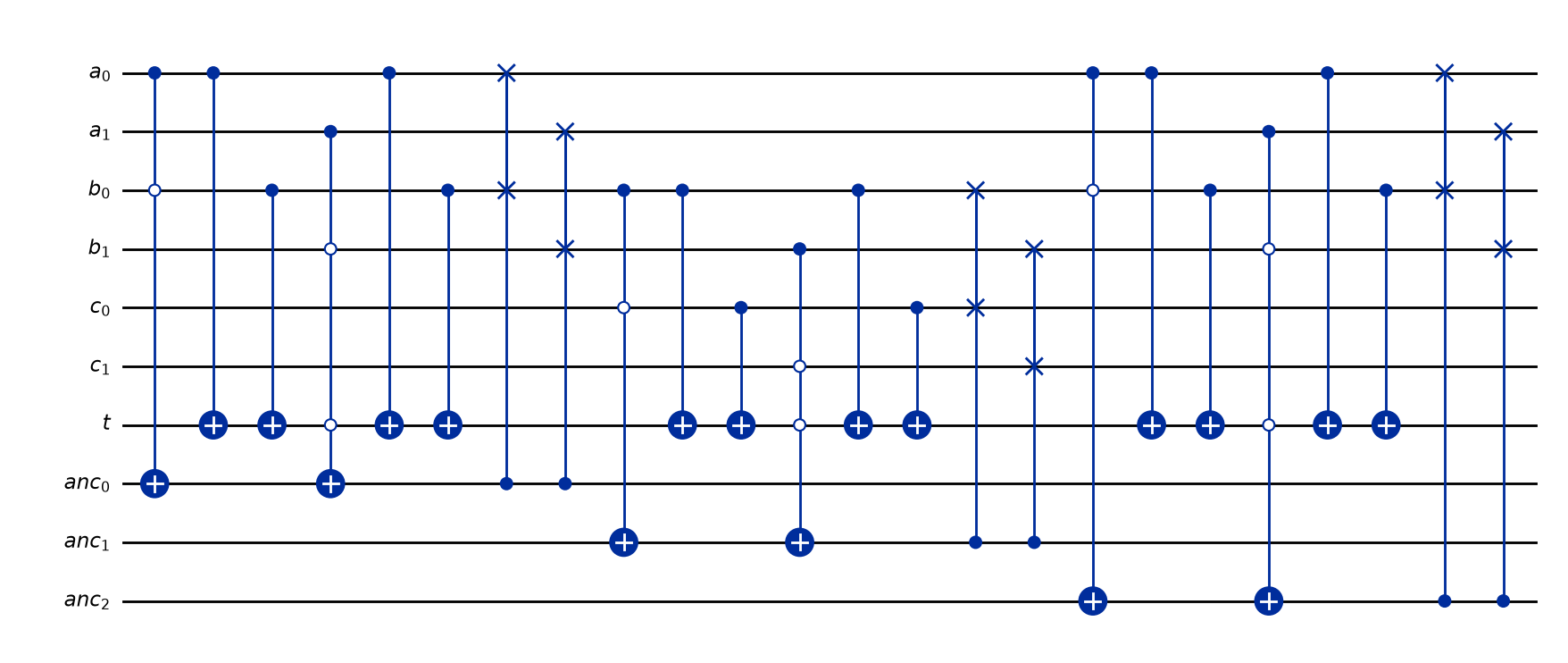}
\caption{Circuit of the three-element sorting network (10 qubits, 24 gates, depth 22). $a,b,c$ are the three two-bit data registers, $t$ the scratch bit, and $\mathrm{anc}_{1\text{--}3}$ the flags of the three comparisons.}
\label{fig:circuit}
\end{figure}

The ``complete'' column of Table~\ref{tab:median} states a practical problem: a quantum median filter with a standard $3\times3$ window on 8-bit grey levels and an $8\times8$ image needs $103$ logical qubits, of which $94$ belong to the sorting network itself. For a practical $2^{n}\times2^{n}$ image the position register takes $2n$ qubits---$16$ at $256\times256$---bringing the total near $110$. Current hardware offers tens of usable logical qubits per circuit, so only ``patches plus small windows plus shallow quantisation'' is feasible. Figure~\ref{fig:circuit} shows the circuit of the three-element prototype.

\subsection{Linear-system solving and scaling}

Table~\ref{tab:hhl} gives the solve results at different sizes and regularisation strengths. The condition number grows as $\lambda$ decreases, the iteration count grows with it, and all residuals reach the $10^{-10}$ level.

\begin{table}[htbp]
\centering
\caption{Condition number and conjugate-gradient behaviour of the regularised denoising system}
\label{tab:hhl}
\small
\renewcommand{\arraystretch}{1.2}
\begin{tabularx}{\textwidth}{@{}Y r r r r Y@{}}
\toprule
$n$ & $\lambda$ & $N$ & $\kappa$ & CG iterations & relative residual \\
\midrule
$8$  & $0.1$ & $64$   & $1.73$  & $11$ & $7.4\times10^{-11}$ \\
$16$ & $0.1$ & $256$  & $1.78$  & $12$ & $2.5\times10^{-11}$ \\
$16$ & $0.5$ & $256$  & $4.80$  & $22$ & $7.6\times10^{-11}$ \\
$32$ & $0.5$ & $1\,024$ & $4.95$ & $23$ & $9.1\times10^{-11}$ \\
$32$ & $2.0$ & $1\,024$ & $16.37$ & $44$ & $6.5\times10^{-11}$ \\
\bottomrule
\end{tabularx}
\end{table}

As $\kappa$ rises from $1.7$ to $16.4$ the CG iteration count rises from $11$ to $44$, roughly the $O(\sqrt{\kappa})$ scaling expected in theory. The same result quantifies the precision requirement of HHL phase estimation: doubling $\kappa$ adds one bit of precision and doubles the circuit depth---the quantitative basis for the claim in \S\ref{sec:hhl} that ``the condition number must not be too large''.

\subsection{Classical baselines}

To provide a comparable reference we take a single standard image---\emph{cameraman}, $256\times256$, 8-bit greyscale---and add zero-mean additive white Gaussian noise (independent and identically distributed per pixel) at three levels ($\sigma=0.05,0.10,0.20$) with three independent realisations per level. No Poisson, salt-and-pepper, speckle or multiplicative noise is mixed in. At $\sigma=0.10$ this gives three samples, compared over seven classical methods in Table~\ref{tab:baseline}. The image is processed at its native pixel count, with no interpolation, so that no artificial detail enters the comparison.

\textbf{Why this image}: earlier drafts used Lena (its copyright and representativeness have both been questioned) and then two medical sections (strong evidence, but dependent on licensed material). Cameraman is distributed with \texttt{scikit-image} (\texttt{data.camera}), carries no restriction on research use, and contains both large smooth regions (sky, lawn) and structures one or two pixels wide (tripod legs, the outline of the figure)---the pair of conditions needed to expose over-smoothing. Its limit should be stated plainly: one $256\times256$ image with a Gaussian model gives three samples per noise level, enough to illustrate an ordering but not enough for a population claim, and no conclusion here is extrapolated to other data classes.

\begin{table}[htbp]
\centering
\caption{Classical denoising baseline (cameraman $256\times256$, 3 noise realisations $=3$ samples; $\sigma=0.10$ is a representative level---the full three-level PSNR curves are in Figure~\ref{fig:curve}; native pixel count)}
\label{tab:baseline}
\small
\renewcommand{\arraystretch}{1.2}
\begin{tabularx}{\textwidth}{@{}Y c c c Y@{}}
\toprule
Method & PSNR / dB & SSIM & gain / dB & complexity \\
\midrule
Noisy & $20.52\pm0.03$ & $0.390$ & --- & --- \\
Mean $3\times3$ & $25.66\pm0.02$ & $0.644$ & $5.14$ & $O(N)$ \\
Gaussian $\sigma_s=1$ & $26.07\pm0.02$ & $0.693$ & $5.55$ & $O(N)$ \\
Median $3\times3$ & $25.31\pm0.04$ & $0.585$ & $4.79$ & $O(N\log w)$ \\
Median $5\times5$ & $24.75\pm0.05$ & $0.645$ & $4.23$ & $O(N\log w)$ \\
Wavelet BayesShrink & $25.89\pm0.03$ & $0.655$ & $5.37$ & $O(N)$ \\
Non-local means & $\mathbf{28.02\pm0.03}$ & $\mathbf{0.743}$ & $\mathbf{7.50}$ & $O(N^2)$ \\
Total variation & $27.54\pm0.17$ & $\mathbf{0.745}$ & $7.02$ & $O(N\cdot\text{iter})$ \\
\bottomrule
\end{tabularx}

\vspace{2pt}
\footnotesize Note: values are mean $\pm$ standard deviation over 3 samples (cameraman $256\times256$, three realisations at each noise level); per-sample details are in \texttt{fig/baseline\_stats.csv}. NLM uses $h=0.8\sigma$, $5\times5$ patches and an $11\times11$ search window; TV weight $0.08$; the wavelet is 3-level BayesShrink. All parameters are untuned defaults applied identically at every noise level; the highest value in each of the PSNR, SSIM and gain columns is in bold.
\end{table}

\begin{figure}[htbp]
\centering
\includegraphics[width=\textwidth]{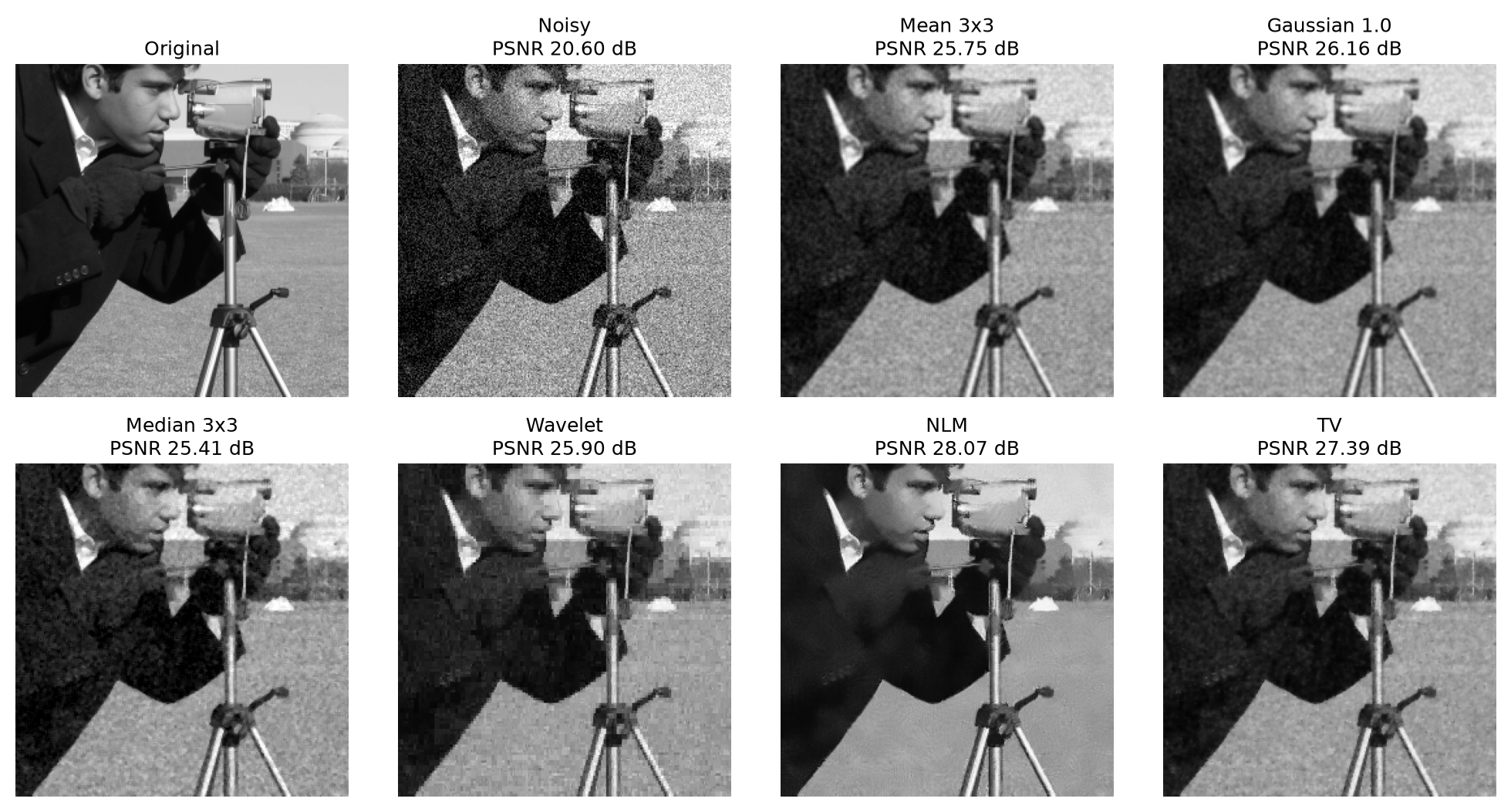}
\caption{Visual comparison of seven classical filters on the $256\times256$ cameraman test image, Gaussian noise $\sigma=0.10$, single realisation. Row 1: original, noisy, mean $3\times3$; row 2: Gaussian $\sigma_s=1$, median $3\times3$, median $5\times5$; row 3: wavelet BayesShrink, non-local means, total variation. Every panel is the output of its own run, not a crop of a mosaic. Numbers are the single-realisation values shown in the panel; the 3-realisation means and standard deviations are in Table~\ref{tab:baseline}.}
\label{fig:denoise}
\end{figure}

Figure~\ref{fig:denoise} gives the visual comparison on the cameraman image. Non-local means is the cleanest on the tripod legs and along the outline of the figure, where structures are one or two pixels wide. Median $5\times5$ removes those thin structures together with the noise and lands at $24.75$\,dB, the lowest of the seven and $0.92$\,dB below the plain $3\times3$ mean; median $3\times3$ is $25.31$\,dB and is likewise below the mean. The wavelet leaves fine streaks in the flat sky and lawn regions, where the noise is weakest. The $3.27$\,dB span between the best and the worst method is visible rather than abstract: the thinnest tripod leg survives in the NLM panel and vanishes in the median $5\times5$ panel---the recurring case where a few decibels correspond to a structural difference that matters.

\begin{figure}[htbp]
\centering
\includegraphics[width=0.62\textwidth]{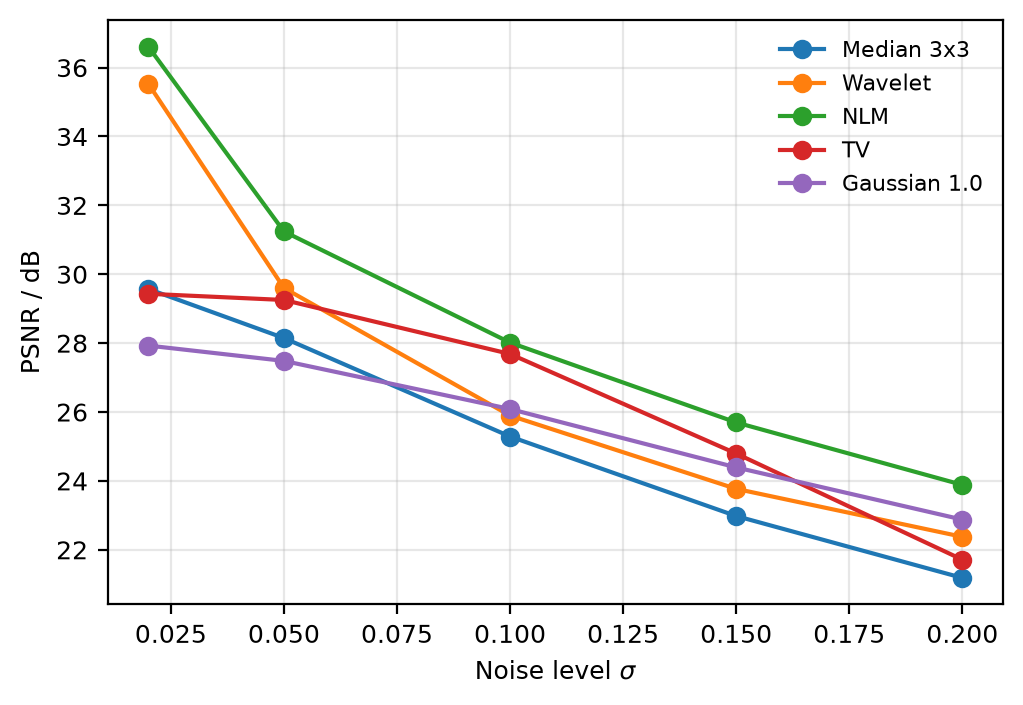}
\caption{PSNR against noise level (mean of three realisations of the cameraman image, error bars of one standard deviation). Reading the three plotted curves, non-local means leads at every noise level: $1.7$--$3.9$\,dB above the mean filter and $1.0$--$2.1$\,dB above the strongest of the other six. The ordering below it is not stable---median $3\times3$ ranks third at $\sigma=0.05$ ($28.14$\,dB, behind NLM and the wavelet) and last at $\sigma=0.20$ ($21.11$\,dB)---so what decides the outcome is how well the filter's window matches the noise scale, not the nominal name of the algorithm.}
\label{fig:curve}
\end{figure}

\subsection{Discussion}

Four points need stating:

\begin{enumerate}
  \item \textbf{The quantum experiments verify circuit correctness, not speedup.} qiskit's state-vector simulation runs on a classical computer with a cost exponential in the qubit count, bearing no relation to the real cost of quantum hardware. Table~\ref{tab:neqr} and Fig.~\ref{fig:circuit} mean ``the circuit is right'', not ``it is faster''.
  \item \textbf{Median filtering is not the best performer here.} Table~\ref{tab:baseline} shows median $3\times3$ trailing non-local means by $2.7$\,dB in PSNR and $0.16$ in SSIM, and median $5\times5$ at $24.75$\,dB, the worst of the seven---$0.92$\,dB below the plain $3\times3$ mean. On a natural image the structures that an order statistic is supposed to preserve are one or two pixels wide, so a $5\times5$ window removes them together with the noise. This does not contradict \S\ref{sec:median}, where the quantum median filter has the cleanest scaling: scaling advantage and denoising quality are independent dimensions, and the former does not imply the latter. This distinction matters in writing---$O(\log N)$ should not be used as a synonym for ``better''.
  \item \textbf{The crossover is extremely convention-sensitive.} \S\ref{sec:complex} gives three conventions spanning $2.6\times10^{3}$ to $5\times10^{5}$; here we add only one observation: the same physical question differs by two orders of magnitude depending on how sparsity, constants and readout are booked. Any acceleration claim without a declared convention should be treated as irreproducible.
  \item \textbf{Classical baselines keep improving.} Our wavelet, total variation and NLM implementations use default parameters without tuning; even so NLM reaches $28.02$\,dB on average. Discriminative networks and diffusion models typically add another $2$--$3$\,dB at the same noise level (not measured here; a literature-level estimate), and competing with that level is very hard for quantum schemes.
\end{enumerate}
% ============================================================
\section{Open problems}\label{sec:open}
% ============================================================

\subsection{The theoretical lower bound on data loading}

Without a qRAM, preparing an $n$-qubit state from classical data costs $\Omega(N)$ queries---a conclusion in direct conflict with the intuition of ``quantum speedup''. The sparse qRAM of Kerenidis and Prakash~\cite{kerenidis2017} reduces the query to $O(\log N)$ under specific assumptions, but its physical realisation needs $O(N)$ addressable cells with coherent access, an extreme engineering difficulty. Recent ``quantum image transformer'' (QViT) style work attempts to generate states carrying image statistics with shallow circuits, bypassing explicit encoding; the price is that particular pixel values are no longer guaranteed.

\subsection{The cost of non-unitary operations}

Sorting, thresholding, pooling and nonlinear activation---the core building blocks of denoising---are not unitary. Embedding them in a quantum circuit takes one of three routes: ancilla plus measurement (introducing collapse), block encoding plus polynomial approximation (introducing error and depth), or variational circuit fitting (introducing training cost). None is free. In \S\ref{sec:median} we circumvented the non-unitarity of sorting with a reversible sorting network, at the price of ancillas growing linearly with the window; in \S\ref{sec:qwt} we conceded that the threshold can only be approximated.

An unsolved theoretical question is: \textbf{what is the ancilla lower bound for the quantum implementation of a given nonlinear operator?} This is related to the ancilla bounds of reversible computing, but no result specific to image operators exists.

\subsection{From ``output an image'' to ``output a decision''}

If the premise of not outputting pixel-wise is accepted, the applicable scope of quantum denoising expands considerably: image quality assessment, noise-level estimation, global correlation analysis and anomaly detection all reduce to a few scalars, and amplitude estimation~\cite{brassard2002} then brings the readout cost to $O(1/\epsilon)$, while the variable-time amplitude estimation of Childs et al.~\cite{childs2017} further removes the need for a prior $\epsilon$. This is a far more realistic path than a ``quantum BM3D'', yet it currently attracts little attention.

\subsection{Noise robustness}

\S\ref{sec:complex} already noted the structural conflict of ``noise for noise''. Feasible mitigations include noise-aware training of variational circuits, zero-noise extrapolation (ZNE), and compressing circuit depth to $O(\log N)$. But each of these adds classical overhead, further eroding the theoretical advantage. Real performance on fault-tolerant machines exists only as order-of-magnitude estimates, without end-to-end resource accounting.

\subsection{The missing benchmark}

The most serious methodological problem of the field is the \textbf{absence of a common benchmark}. Published work typically exhibits three problems:

\begin{enumerate}
  \item \textbf{comparing circuit complexity only, not end-to-end time};
  \item \textbf{validating on $4\times4$ or $8\times8$ toy images}, too small to exhibit scaling;
  \item \textbf{not reporting preparation and readout}, hiding the $O(N)$ stages.
\end{enumerate}

The review of Yan et al.~\cite{yan2017} already noted this. To move the field forward, a public protocol analogous to the classical denoising benchmarks should be established: a fixed image set, fixed noise models, and reporting of all resources including preparation and readout.

\subsection{Fusion with learning methods}

Quantum convolutional networks~\cite{cong2019} and quantum autoencoders offer another possibility: not to reproduce a classical algorithm exactly, but to learn a quantum prior. The advantage is parameter efficiency ($O(\mathrm{poly}\log N)$ parameters), the disadvantage the training cost and barren plateaus~\cite{cerezo2021}. No quantum model has yet surpassed classical networks on a real image denoising task; progress in this direction depends on hardware rather than on algorithms.

% ============================================================
\section{Conclusion}
% ============================================================

This paper has surveyed the quantum algorithms for image denoising. The core conclusions condense to three points.

\textbf{First, representation and preparation are the foundation, and also the cost centre.} NEQR provides a lossless digital encoding that lets the grey register participate directly in controlled operations, at the price of $O(qN\log N)$ preparation gates. FRQI trades fewer qubits for polynomial preparation, but sacrifices grey-level precision. Any complexity claim about a ``quantum image algorithm'' that does not state its representation and preparation is incomplete.

\textbf{Second, the three classical routes map onto three classes of quantum operators, but only one retains a clean scaling advantage.} Neighbourhood order statistics can be realised by reversible sorting networks whose circuit size grows only logarithmically in $N$ and which need no non-unitary operation---in our view the direction most worth pursuing. Transform-domain methods are constrained by the non-unitarity of thresholding, and linear-system methods by the condition number and the readout bottleneck; both degrade to $O(N)$ end to end.

\textbf{Third, the end-to-end complexity is decided by readout, not by the algorithm.} The criteria were given in \S\ref{sec:complex} as a four-stage decomposition, and we do not repeat them here; what we stress is the implication for reporting practice: any claim of ``exponential speedup'' that does not state the cost of preparation and readout is not reproducible. This requirement, together with the noise level of current NISQ hardware, constitutes the necessary correction to the over-heated narrative of ``quantum image processing''.

For practitioners our advice is unambiguous: for the foreseeable future, ordinary image denoising should continue to use classical methods (non-local means, BM3D, learned networks); the value of quantum schemes lies in offering a scaling possibility for very large, low-dimensional-output scientific imaging problems (remote sensing, astronomy, particle-physics detectors), not in replacing existing image-processing pipelines. This paper therefore makes no claim that quantum denoising will replace the classical denoising pipeline in the near term.

At the methodological level the field urgently needs three things: a unified benchmark protocol, a reporting standard for complexity that includes preparation and readout, and end-to-end measurements on real hardware rather than simulators. Without these three, the ``exponential speedup'' in the literature will stay in the titles.

% ============================================================
\appendix
\section{Code inventory}
% ============================================================

All scripts live in \texttt{code/} beside this file and run directly. Beyond Python packages they depend on no external files: the test image (\texttt{original\_cameraman.png}) ships with the code in \texttt{code/fig/}, so no download is needed at run time. The Lena image and the licensed medical sections used in earlier versions have been removed; the reason is given in \S\ref{sec:exp}.

\begin{table}[htbp]
\centering
\caption{Companion scripts}
\label{tab:code}
\small
\renewcommand{\arraystretch}{1.25}
\begin{tabularx}{\textwidth}{@{}Y l X@{}}
\toprule
File & lines & Purpose \\
\midrule
\texttt{q1\_neqr.py} & $\sim$130 & NEQR encoding, analytic-state comparison, sampled reconstruction \\
\texttt{q2\_quantum\_median.py} & $\sim$150 & reversible comparator, sorting network, three correctness checks \\
\texttt{q3\_hhl\_denoise.py} & $\sim$140 & linear-system construction, CG solve, HHL resources and crossover \\
\texttt{q4\_classical\_baselines.py} & $\sim$190 & seven baselines, cameraman $\times$ 3 repetitions, 3$\times$3 panel grid, PSNR/SSIM, CSV \\
\texttt{q5\_draw\_circuit.py} & $\sim$35 & circuit diagram export \\
\bottomrule
\end{tabularx}
\end{table}

\section{Reproduction steps}
% ============================================================

\begin{enumerate}
  \item install dependencies: \texttt{pip install qiskit numpy scipy \allowbreak scikit-image \allowbreak matplotlib \allowbreak pywavelets \allowbreak pylatexenc};
  \item enter \texttt{code/} and run \texttt{q1}--\texttt{q5} in order;
  \item check the outputs: \texttt{q1} reports fidelity, \texttt{q2} the three checks, \texttt{q3} the conditioning and the two scaling columns plus the printed crossover, \texttt{q4} the plots and \texttt{fig/baseline\_stats.csv};
  \item run \texttt{pdflatex} twice in the project root to build this document.
\end{enumerate}

If the comparator truth table in \texttt{q2} fails, the most likely cause is the bit-order convention of \texttt{ctrl\_state}: in qiskit the $i$-th bit of the integer \texttt{ctrl\_state} corresponds to the $i$-th element of the \texttt{control\_qubits} list, the reverse of the ``left to right'' convention used for strings. This is the most common source of error when implementing such circuits.

% ============================================================
\section*{Statements}
% ============================================================

\paragraph{Use of generative tools} Generative artificial intelligence tools were used for literature verification, code debugging and language editing. All technical judgements, numerical results and conclusions were independently checked and are the responsibility of the author; every tool output was verified item by item, and entries whose provenance could not be established were removed (see \S\ref{sec:relate}).

\paragraph{Data and code availability} The five scripts and the per-sample statistics file (\texttt{baseline\_stats.csv}) are submitted as supplementary material alongside the paper, with the random seed fixed (2024). Environment: Python 3.13.18, qiskit 2.6.3, numpy 2.5.5, scipy 1.18.1, scikit-image 0.26.0, matplotlib 3.11.2. All quantum results come from a state-vector simulator; no hardware data are included. A permanent repository DOI will be added upon acceptance; the scripts and fixed seeds accompanying this submission already allow the per-sample numbers of Table~\ref{tab:baseline} and Figures~\ref{fig:denoise},~\ref{fig:curve} to be reproduced in the same environment.

\paragraph{Image sources and licences} The single test image is \emph{cameraman} ($256\times256$, 8-bit greyscale), the standard test image distributed with \texttt{scikit-image} (\texttt{data.camera}) and used throughout the image-processing literature for research purposes. It contains no personal or clinical data; synthetic Gaussian noise and the filtering that constitutes the experiment are the only transformations applied. No licensed or identifiable material is reproduced in this work.

\paragraph{Author contributions and conflicts} Topic selection, framework, complexity analysis and writing were done by the authors, who also verified the code and the numerical results. The authors declare no competing interests.

% ============================================================

\end{document}